\pdfoutput=1

\documentclass[journal,article,submit,pdftex,moreauthors]{Definitions/mdpi} 

\usepackage{placeins}  
\usepackage{subfig}

\firstpage{1} 
\pubvolume{1}
\issuenum{1}
\articlenumber{0}
\pubyear{2025}
\copyrightyear{2025}
\datereceived{ } 
\daterevised{ } 
\dateaccepted{ } 
\datepublished{ } 
\hreflink{https://doi.org/} 

\Title{The Polarization Barrier: Critical Dynamics of Political Alternatives}

\TitleCitation{Title}

\Author{Nuno Crokidakis $^{1,}$*\orcidA{}, Jaime L. C. da C. Filho  $^{2,}$*\orcidA{}}

\AuthorNames{Firstname Lastname, Firstname Lastname,  and Firstname Lastname}
\AuthorCitation{Lastname, F.; Lastname, F.; Lastname, F.}

\address{%
$^{1}$ \quad Instituto de F\'isica, Universidade Federal Fluminense, Niter\'oi/RJ, Brazil \\
$^{2}$ \quad Instituto Federal do Pará, Campus Castanhal, Castanhal, Pará,  Brazil  
}

\corres{Correspondence: nunocrokidakis@id.uff.br}

\abstract{
  We propose a minimal dynamical model to investigate the viability of alternative political forces in polarized electoral systems. The model consists of two coupled nonlinear differential equations describing the coevolution of political polarization and support for an alternative. The stationary analysis reveals three distinct regimes, separated by two critical thresholds: a polarized state, a coexistence regime and an alternative-dominated state. The first threshold defines a polarization barrier that an initially marginal alternative must overcome to achieve self-sustained growth near the polarized equilibrium. Both thresholds exhibit critical slowing down, with divergent relaxation times and algebraic relaxation at criticality. The local invasion threshold associated with the polarization barrier is shown to persist under a broader class of nonlinear coupling functions. Furthermore, the analysis of transient trajectories reveals that an asymptotically nonviable alternative may temporarily outperform a viable one. Our results thus highlight a fundamental distinction between long-term political viability and electoral performance over finite time horizons, providing a possible collective mechanism for understanding the difficulties faced by political alternatives in polarized environments.
}

\vspace{1cm} 


\begin{document}


\tableofcontents

\section{Introduction}

Political polarization has become a central feature of contemporary electoral competition in many countries around the world 
\cite{mccoy2018,carothers2019,mesquita}. In highly polarized environments, political preferences tend to become increasingly structured around two antagonistic poles, reinforcing partisan identities and turning  electoral disputes into contests in which rejection of the opposing side may become as important as support for one's preferred candidate or political group. As a result, electoral behavior is shaped not only by political preferences, but also by negative attitudes toward competing groups \cite{leeper2014,iyengar2019}.

Such high levels of polarization can have profound consequences for both electoral competition and the functioning of democratic systems 
\cite{svolik2019,arbatli2021}. As political identities become more strongly aligned with opposing camps, voters may evaluate candidates and policies less on their substantive characteristics and more 
through the lens of partisan loyalty and opposition to the rival side. This process can intensify affective polarization, reduce political tolerance and make compromise between competing groups increasingly difficult \cite{mccoy2018,carothers2019,iyengar2019}. In electoral contexts, polarization may also encourage strategic voting, as voters become increasingly concerned with preventing the victory of the 
opposing pole rather than supporting their genuinely preferred alternative \cite{fey1997}. This tendency can concentrate electoral support around the dominant competitors and thereby restrict the space available for 
emerging political forces \cite{goff2019,down2025}. At the same time, persistent polarization may foster dissatisfaction with established political alternatives and contribute to a broader demand for political change \cite{mccoy2021,mccoy2022}.

Polarization may therefore have important and potentially competing consequences for electoral dynamics. On the one hand, it can reinforce 
an established two-pole configuration by increasing the perceived cost of supporting less competitive alternatives. On the other hand, a persistent bipolar conflict may generate dissatisfaction with the dominant political configuration and provide a social environment in which new alternatives become politically attractive. Understanding the conditions under which an alternative political force can emerge, grow and remain competitive in such an environment is therefore an important problem in the study of collective political behavior.

The quantitative study of political and social behavior has benefited considerably from methods developed in statistical physics \cite{castellano2009,parongama2014,serge2008,serge2011,galam_hung,galam_politics,galam_moscovici}, nonlinear dynamics\cite{galam_2026,nuno_celia_2026,jaime_nuno_2} and complex-systems theory 
\cite{csf_sociophys,jusup2022,perc2019,bianconi2023}. Opinion-dynamics models, in particular, provide simplified mathematical representations of how individual interactions can generate collective states such as consensus, fragmentation, coexistence and polarization. Despite their simplicity, such models have demonstrated that complex patterns of collective behavior may emerge from relatively elementary interaction mechanisms \cite{Kaufman2022,Sznajd_review,Vazquez,allan_Celia,galam_2024,galam_2025,bernardo2024,brooks2024,sznajd_pmco,maj_vot_pmco}.

Electoral competition introduces additional mechanisms into this problem. When more than two alternatives are available, voters do not necessarily choose only according to ideological proximity or political preference. Perceived viability, strategic considerations, expectations about other voters, and the desire to prevent an undesirable candidate from winning may also influence electoral decisions. In particular, voters may abandon their genuinely preferred alternative when it is perceived as unlikely to affect the electoral outcome, whereas others may deliberately support less viable candidates for expressive, protest, or longer-term strategic reasons \cite{kroeber2020}. In polarized contests, this trade-off can become particularly important, since the perceived cost of supporting a third alternative may increase when voters fear that doing so could facilitate the victory of their least-preferred major candidate \cite{goff2019,down2025}. Thus, the existence of potential electoral demand for an alternative does not necessarily imply that such an alternative is dynamically viable.

The growth and persistence of alternative political forces have also been investigated through mathematical and computational models. Using an epidemiological analogy, Romero et al. \cite{romero2011} developed compartmental models distinguishing voters with different degrees of receptivity to third-party ideology, third-party supporters and politically active members. Their results revealed persistence thresholds and highlighted the role of a sufficiently dedicated activist core in sustaining a third party under unfavorable conditions, through a backward bifurcation. Agent-based approaches have likewise investigated the breakdown of political duopolies, showing how the presence of a third-party alternative can induce rapid changes in a previously polarized electoral configuration \cite{sobkowicz2016}.

While these studies establish the importance of collective dynamical mechanisms for the viability of political alternatives, the present work addresses a complementary question: how does the mutual feedback between alternative support and political polarization generate a dynamical barrier to the growth of an alternative? Rather than explicitly describing recruitment among different voter compartments, we investigate the coevolution of electoral support and polarization as two distinct macroscopic quantities.

The feedback from alternative support to polarization is also motivated by studies of electoral competition. Theoretical and experimental results indicate that the possibility of third-party entry can affect the positioning of the two major candidates and even increase the polarization of their political platforms \cite{tsakas2018}. Although platform polarization differs conceptually from the macroscopic polarization considered here, these findings support the possibility of a feedback from alternative political forces to the polarized configuration. Such a mutual influence motivates a nonlinear dynamical framework in which political polarization and alternative support evolve as coupled macroscopic variables.

Most existing opinion-dynamics models focus on the microscopic mechanisms through which polarization emerges, evolves, or is suppressed as a collective outcome of interactions among
individuals \cite{Kaufman2022,Vazquez,allan_Celia,galam_2024,galam_2025,bernardo2024,brooks2024,zhang_frontiers,Pinasco}. In such approaches, the dynamical variables typically describe individual opinions, agent populations or opinion distributions, whereas polarization is characterized as an emergent collective state or quantified through macroscopic measures derived from the underlying opinion configuration \cite{musco2021,menale2024}. For instance, Bertotti and Menale \cite{menale2024} investigated the emergence of polarized opinion distributions through interaction-based models, whereas Coco and Menale \cite{coco2026} explored the effects of external influences within a multiscale kinetic framework, deriving evolution equations for the mean opinion and its variance under specific assumptions.

Here, we adopt a complementary coarse-grained perspective. Rather than addressing the microscopic origin of polarization, we treat political polarization itself as a macroscopic dynamical state variable with its own characteristic evolution. Our formulation retains two collective quantities, namely alternative electoral support and the intensity of political antagonism, without explicitly resolving the underlying distribution of individual opinions. In particular, the
polarization variable considered here is not necessarily equivalent to the variance of an opinion distribution. This distinction allows us to investigate a different question: How does polarization, once established, shape the subsequent dynamics of an electoral system?

In this work, we investigate the viability of an alternative political force in an electoral system initially dominated by two competing poles. We formulate a low-dimensional system of coupled nonlinear differential equations describing the temporal evolution of the relevant macroscopic variables and use it to explore how the interaction between political polarization and support for an alternative shapes the electoral dynamics. Rather than attempting to reproduce the full complexity of an electoral process, the model is intended to isolate a minimal set of mechanisms capable of producing qualitatively distinct political regimes.

Within this framework, the viability of an alternative becomes a dynamical question. We show that the competition between the intrinsic growth capacity of an alternative and the suppressing pressure generated by polarization gives rise to two critical thresholds separating three distinct stationary regimes. We characterize the stability of these regimes, the divergence of relaxation times near both thresholds and the algebraic relaxation at criticality. Furthermore, we show that the local invasion criterion associated with the polarization barrier is preserved under more general nonlinear coupling functions.

Beyond the stationary properties, we investigate the transient dynamics of the system and show that long-term viability and short-term electoral performance need not be equivalent. In particular, an asymptotically viable alternative may temporarily perform worse than a nonviable one. This distinction becomes particularly relevant when considering electoral campaigns of finite duration. The proposed framework thus provides a minimal mathematical setting for examining not only whether an alternative political force can overcome the polarization barrier, but also the time scales over which this process takes place.

\section{Materials and methods}

Political competition in many contemporary democracies is increasingly characterized by the coexistence of two dominant and highly polarized political blocs. At the same time, alternative political forces frequently emerge during electoral campaigns, although they often fail to consolidate their electoral support. Motivated by this recurrent phenomenon, we propose a minimal dynamical model describing the coupled evolution of electoral support for an alternative political force and the overall level of political polarization.

We denote by $A(t)\in[0,1]$ the fraction of the electorate supporting an alternative political force outside the two dominant polarized blocs. Depending on the political context, this variable may represent a centrist candidate, an independent movement, or any political alternative that competes with the dominant bipolar structure.

The second dynamical variable, $P(t)\in[0,1]$, represents a normalized macroscopic measure of the intensity of political antagonism between the two dominant blocs. Conceptually, it is more closely related to affective polarization than to ideological distance or electoral concentration. Small values of $P$ correspond to weak antagonism, whereas values close to unity describe electoral environments characterized by intense mutual rejection between the dominant political groups.

Unlike $A$, the variable $P$ does not represent a fraction of the electorate. Consequently, no conservation relation between these two quantities is imposed. In particular, $P=0$ does not necessarily imply ideological consensus, but rather the absence of the antagonistic polarization considered here, whereas $P=1$ represents an idealized limit of maximum antagonism.

From an operational perspective, $P(t)$ could be estimated through normalized survey-based indicators of intergroup hostility, reciprocal rejection or affective distance between supporters of the dominant political blocs. In the present theoretical framework, however, $P$ is treated as a phenomenological collective variable, without assuming a particular microscopic origin or empirical measurement procedure.

The temporal evolution of both quantities is described by
\begin{eqnarray} \label{eq1}
\frac{dA}{dt} & = & \beta A\,(1-A) - \delta P\,A \\ \label{eq2}
\frac{dP}{dt} & = & \alpha\,(1-A)(1-P) - \mu\,P.
\end{eqnarray}
\noindent
The first equation assumes that the electoral support for the alternative political force grows through a logistic mechanism with intrinsic growth rate $\beta$. This term represents campaign effects, interpersonal influence, media exposure, and other processes that increase political support while naturally saturating as the available electorate decreases.

An important property of Eq. \eqref{eq1} is that $A=0$ constitutes an invariant boundary of the dynamics, i.e., $A(0)=0$ implies $A(t)=0$ for all $t\geq 0$. Consequently, the model describes the conditions under which an initially marginal political alternative can grow and persist, rather than its spontaneous emergence from a state of strictly zero support. The latter would require an additional mechanism of support generation, which is beyond the scope of the present minimal formulation.

The parameter $\delta$ controls the sensitivity of alternative support to political polarization. One possible microscopic mechanism underlying this coupling is strategic voting \cite{anderson2022}. In a polarized contest, voters who would otherwise support an alternative may instead coordinate around one of the dominant poles in order to prevent the victory of their least-preferred competitor. Accordingly, $\delta$ can be interpreted as the efficiency with which a given level of polarization is translated into strategic-voting pressure against the alternative. The term $-\delta PA$ therefore provides a coarse-grained representation of this mechanism. The bilinear form is the simplest phenomenological choice that accounts for a suppression mechanism whose intensity increases with both polarization and existing alternative support.

The dynamics of political polarization is described by the second equation. The production term $\alpha(1-A)(1-P)$ incorporates the hypothesis that the strengthening of an alternative political force may reduce the centrality of the antagonism between the two dominant blocs, thereby weakening the production of polarization. This mechanism does not require the alternative to occupy a moderate ideological position. The linear dependence on $(1-A)$ represents the simplest phenomenological description of this inhibitory effect, whereas the factor $(1-P)$ accounts for the saturation of polarization.

Finally, the term $-\mu\,P$ represents the spontaneous relaxation of political polarization due to institutional stabilization, issue exhaustion, or the gradual loss of political confrontation. The parameter $\mu$ therefore defines the intrinsic relaxation rate of polarization.

We acknowledge that political polarization may also favor the growth of alternative political forces under certain circumstances, for instance, by stimulating protest voting or mobilizing voters dissatisfied with the dominant blocs. The present model focuses on the complementary situation in which the suppressive effects of polarization, particularly those associated with strategic voting, prevail over such mobilization mechanisms. This assumption therefore defines the scope of the proposed phenomenological framework rather than a general property of polarized electoral systems.

Despite containing only four independent parameters $(\alpha,\beta,\delta,\mu)$, the proposed model incorporates a positive feedback mechanism mediated by mutual inhibition: stronger polarization suppresses political alternatives, while weaker alternative support favors the production of polarization. The particular functional forms adopted here constitute minimal phenomenological representations of these mechanisms rather than universal behavioral laws. As shown in Appendix \ref{robust_polar_barrier}, the polarization barrier and the associated local invasion criterion are preserved under more general nonlinear coupling functions, although the detailed phase structure may depend on their specific forms.


\section{Results}

The stationary solutions of the system are obtained by imposing $\frac{dA}{dt}=\frac{dP}{dt}=0$. From Eqs. \eqref{eq1} and \eqref{eq2}, one obtains
\begin{align}
A^*\left[\beta(1-A^*)-\delta P^*\right] = 0
\label{eq3}\\ 
\alpha\,(1-A^*)(1-P^*) - \mu\,P^* = 0
\label{eq4}
\end{align} 
\noindent
From Eq. \eqref{eq3}, we can see that two distinct branches naturally emerge. The first corresponds to the absence of an alternative political force, $A_1^*=0$. Substituting this solution in Eq. \eqref{eq4}, yields
\begin{equation} \label{eq5}
P_1^* = \frac{\alpha}{\alpha+\mu}.
\end{equation}

Therefore, one stationary solution is $(A_1^*,P_1^*)=(0, \frac{\alpha}{\alpha+\mu})$. This state represents a fully bipolar political system in which alternative political forces fail to establish themselves and the electoral system remains organized around the two dominant poles, while the polarization level is determined by the balance between its production $\alpha$ and relaxation $\mu$. 

The second branch is obtained from Eq. \eqref{eq3}, which gives $P^* = \frac{\beta}{\delta}(1-A^*)$. Combining this expression with the stationary condition for $P^*$ obtained from Eq. \eqref{eq4}, we obtain two other solutions, namely
\begin{eqnarray} \label{eq6}
A_2^* & = & 1 - \frac{\alpha\delta - \mu\beta}{\beta\alpha} \\ \label{eq7}
P_2^* & = & 1 - \frac{\mu\beta}{\delta\alpha}
\end{eqnarray}
\noindent
and a trivial solution $(A_3^*,P_3^*)=(1,0)$, where the polarization vanishes and only the alternative political force survives.

The second solution $(A_2^*,P_2^*)$ corresponds to the coexistence of a polarized environment with finite electoral support for an alternative political force. Its physical admissibility requires both $0\leq A_2^*\leq 1$ and $0\leq P_2^*\leq 1$. From Eqs. \eqref{eq6} and \eqref{eq7}, these conditions are simultaneously satisfied for
\begin{equation}
\frac{\alpha\delta}{\alpha+\mu}
\leq\beta\leq
\frac{\alpha\delta}{\mu}.
\end{equation}
\noindent
The lower bound follows from $A_2^*\geq 0$, whereas the upper bound follows from $P_2^*\geq 0$. Within this interval, the remaining conditions $A_2^*\leq 1$ and $P_2^*\leq 1$ are also satisfied. At the lower boundary of this interval, the coexistence solution coincides with the polarized stationary state $(A_1^*,P_1^*)$, whereas at the upper boundary it coincides with the alternative-dominated state $(A_3^*,P_3^*)$. A genuine coexistence state, with both variables strictly between zero and unity, therefore exists only within the open interval.

The Jacobian matrix of the model defined by Eqs. \eqref{eq1} and \eqref{eq2} can be written as 
\begin{equation} \label{eq11}
J(A,P) =
\begin{pmatrix}
\beta(1-2\,A) - \delta\,P &   \,\,\,\,\, -\delta\,A \\
-\alpha(1-P) &    -\alpha(1-A) - \mu
\end{pmatrix}.
\end{equation}

The stationary solutions, together with the linear stability analysis presented in Appendix \ref{stability}, reveal the existence of two critical thresholds,
\begin{eqnarray} \label{beta1}
\beta_c^{(1)} & = & \frac{\alpha\delta}{\alpha+\mu},  \\ \label{beta2}
\beta_c^{(2)} & = & \frac{\alpha\delta}{\mu},
\end{eqnarray}
which satisfy $\beta_c^{(1)}<\beta_c^{(2)}$ for positive parameter values. These thresholds divide the parameter space into three qualitatively distinct dynamical regimes. For $\beta<\beta_c^{(1)}$, the stable stationary state is given by $(A_1^{*},P_1^{*})=\left(0,\frac{\alpha}{\alpha+\mu}\right)$, corresponding to a polarized state in which the alternative political force cannot sustain itself. At the first threshold, the coexistence branch continuously emerges from this polarized state. For $\beta_c^{(1)}<\beta<\beta_c^{(2)}$, the stable solution satisfies $0<A^*<1$ and $0<P^*<1$, so that a finite alternative political force coexists with a finite level of polarization. Finally, at $\beta=\beta_c^{(2)}$, the coexistence branch reaches $(A_3^*,P_3^*)=(1,0)$; for $\beta>\beta_c^{(2)}$, this alternative-dominated state is stable. Thus, rather than predicting a direct transition from a polarized bipolar configuration to complete dominance of the alternative, the model naturally generates an intermediate coexistence regime.

The stability analysis presented in Appendix \ref{stability} also establishes the global convergence of the dynamics for interior initial conditions. Thus, the asymptotic regime is uniquely determined by the model parameters, independently of the initial levels of alternative support and polarization within the interior of the physical domain. The model therefore exhibits neither bistability nor sustained oscillations.

Moreover, the two critical thresholds correspond to transcritical bifurcations, at which stability is exchanged between the corresponding stationary branches (see Appendix \ref{app:critical}). Figure \ref{fig1} illustrates the three stationary regimes and the continuous nature of both transitions for a representative set of parameters.

The two thresholds also reveal how the different mechanisms control the accessibility of these regimes. Both $\beta_c^{(1)}$ and $\beta_c^{(2)}$ increase with $\delta$, indicating that a stronger suppressive effect of polarization requires a larger intrinsic growth rate $\beta$ for the alternative either to become viable or ultimately to dominate. Increasing the polarization-production rate $\alpha$ has a similar inhibiting effect, although the two thresholds respond differently: $\beta_c^{(1)}$ increases with $\alpha$ and approaches $\delta$ asymptotically, whereas $\beta_c^{(2)}$ grows linearly with $\alpha$. Conversely, increasing the polarization-relaxation rate $\mu$ lowers both thresholds, enlarging the parameter region in which the alternative can persist and expand.

Within the coexistence regime, the stationary solutions satisfy $\partial A^*/\partial\beta=\delta/\beta^2>0$ and $\partial P^*/\partial\beta=-\mu/(\alpha\delta)<0$. Thus, increasing the intrinsic growth capacity of the alternative simultaneously increases its stationary support and decreases the stationary level of polarization.

\begin{figure}[t]
\begin{center}
\vspace{6mm}
\includegraphics[width=0.8\textwidth,angle=0]{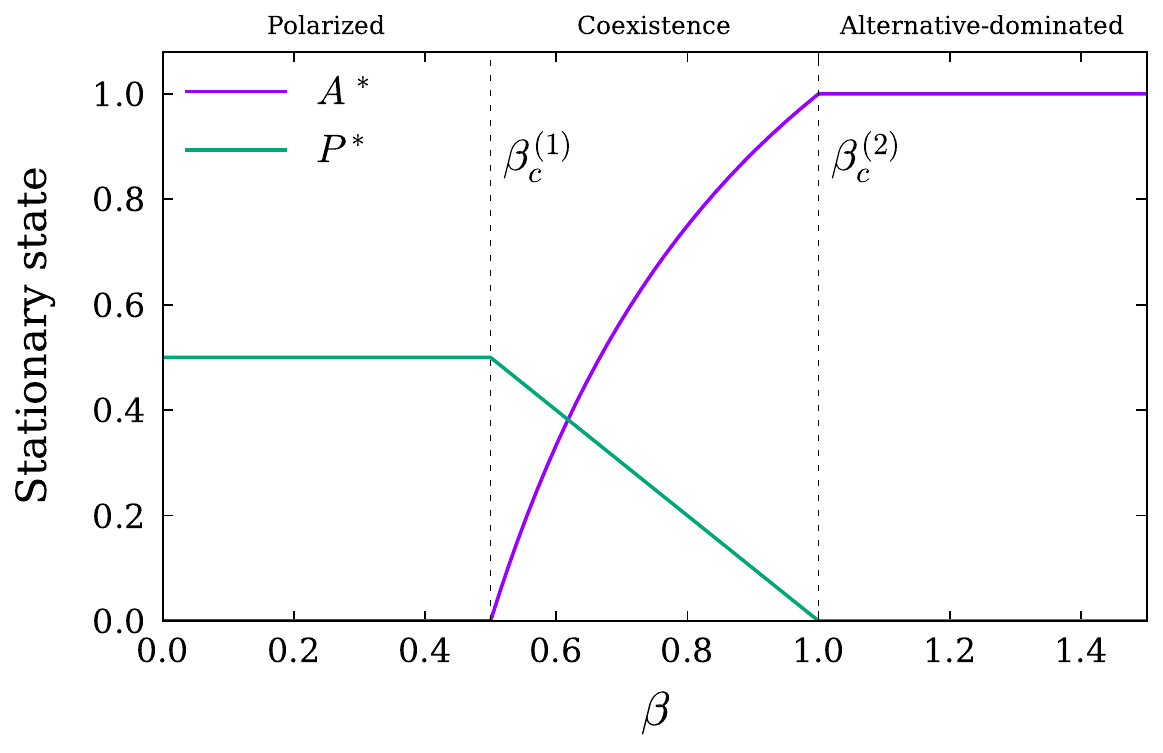}
\end{center}
\caption{Stationary values of the alternative political support $A^*$ and political polarization $P^*$ as functions of the intrinsic growth rate $\beta$, for $\alpha=\mu=\delta=1$. The vertical dashed lines indicate the two critical thresholds, $\beta_c^{(1)}$ and $\beta_c^{(2)}$, given by Eqs. \eqref{beta1} and \eqref{beta2}, respectively, which separate the polarized, coexistence and alternative-dominated regimes. Below $\beta_c^{(1)}$, the alternative cannot sustain itself and the system remains in the polarized state. Within the coexistence regime, $A^*$ increases continuously while $P^*$ decreases, until the alternative-dominated state $(A^*,P^*)=(1,0)$ is reached at $\beta_c^{(2)}$.}
\label{fig1}
\end{figure}

Based on the previous results, one can identify the basic reproduction number $R_0$ of the model, 
\begin{equation} \label{eq9}
R_0 = \frac{\beta(\alpha+\mu)}{\alpha\delta} = \frac{\beta}{\beta_c^{(1)}}    
\end{equation}

The dimensionless quantity $R_0$ summarizes the competition between the mechanisms promoting alternative electoral support and those reinforcing polarized electoral competition. For $R_0<1$, the alternative cannot persist, whereas $R_0>1$ allows for its long-term viability when initially present.

More precisely, $R_0$ characterizes the invasion capacity of an initially marginal alternative in an electoral environment close to the polarized stationary state. Indeed, for small positive values of $A$ and $P\simeq P_1^*$, Eq. \eqref{eq1} reduces to
\begin{equation}
\frac{dA}{dt}\simeq
\delta P_1^*(R_0-1)A.
\end{equation}
Thus, $R_0>1$ implies that the polarized stationary state is unstable against the introduction of a small alternative political force.

This condition should not be interpreted as a criterion for instantaneous growth under arbitrary initial conditions. As discussed below, the transient dynamics also depends on the initial configuration of the electoral system.

A particularly useful interpretation follows by noting that $R_0$ can be written as 
\begin{equation} \label{eq10}
R_0=\frac{\beta}{\delta P_1^*}    
\end{equation}
\noindent
where $P_1^*$ is given by Eq. \eqref{eq5}. In this form, $R_0$ directly compares the intrinsic growth capacity of the alternative, $\beta$, with the effective suppressing pressure exerted by the polarized environment, $\delta P_1^*$. The latter defines the \textit{polarization barrier} that an initially marginal alternative must overcome to invade the polarized stationary state.

\begin{figure}[t]
\begin{center}
\vspace{6mm}
\includegraphics[width=0.7\textwidth,angle=0]{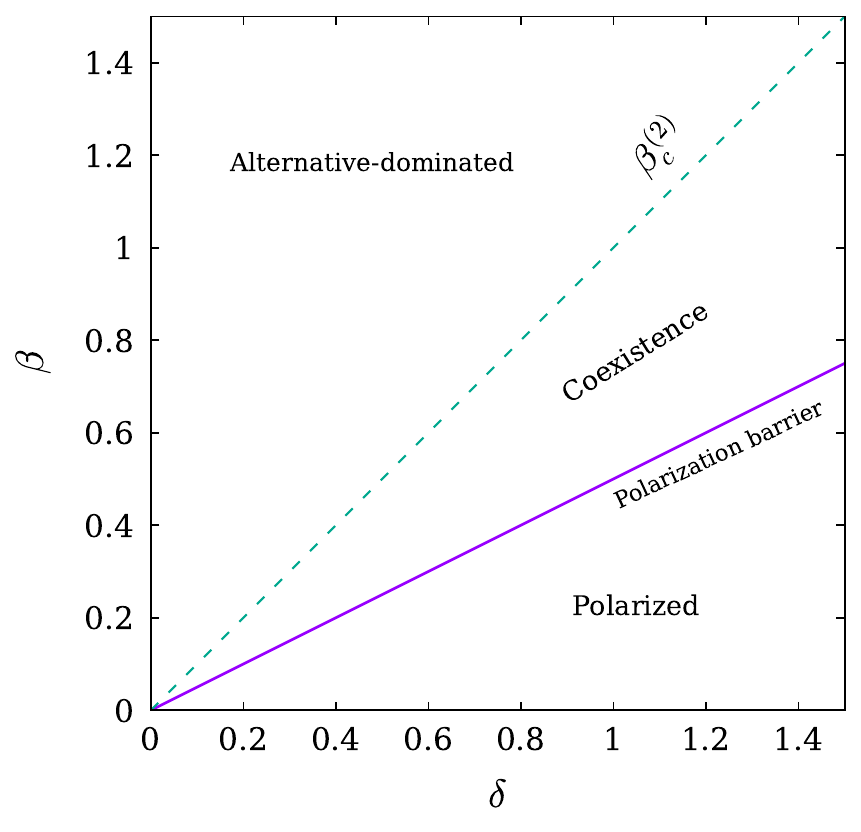}
\end{center}
\caption{Phase diagram in the $(\delta,\beta)$ parameter plane for $\alpha=\mu=1$. The solid line represents the first critical threshold, $\beta_c^{(1)}$, which defines the \textit{polarization barrier} separating the polarized regime from the coexistence regime. The dashed line represents the second critical threshold, $\beta_c^{(2)}$, above which the alternative-dominated state becomes stable. Increasing the sensitivity to polarization $\delta$ therefore raises the intrinsic growth capacity $\beta$ required for an alternative political force to become dynamically viable.}
\label{fig2}
\end{figure}

Figure \ref{fig2} summarizes the resulting phase structure in the $(\delta,\beta)$ parameter plane, highlighting the polarization barrier separating the polarized and coexistence regimes.

In Appendix \ref{app:relax_dyn}, we present analytical results for the relaxation dynamics of the model. The linearized dynamics around the coexistence stationary state is governed by two real and negative eigenvalues, with the slowest mode defining a characteristic relaxation time
\begin{equation}
\tau_{\rm slow}=\frac{1}{|\lambda_{\rm slow}|},
\end{equation}
where $\lambda_{\rm slow}$ is the eigenvalue closest to zero.

As the first critical threshold is approached from within the coexistence regime, the slow eigenvalue vanishes. For $\beta\to\beta_c^{(1)+}$, the corresponding relaxation time diverges according to
\begin{equation}
\tau_{\rm slow}\sim
(\beta-\beta_c^{(1)})^{-1}.
\label{eq:scaling_first}
\end{equation}
The first critical threshold therefore affects not only the stationary viability of the alternative but also the characteristic time scale of the collective dynamics. This divergence represents a critical slowing down associated with the polarization barrier.

\begin{figure}[t]
\begin{center}
\vspace{6mm}
\includegraphics[width=0.7\textwidth,angle=0]{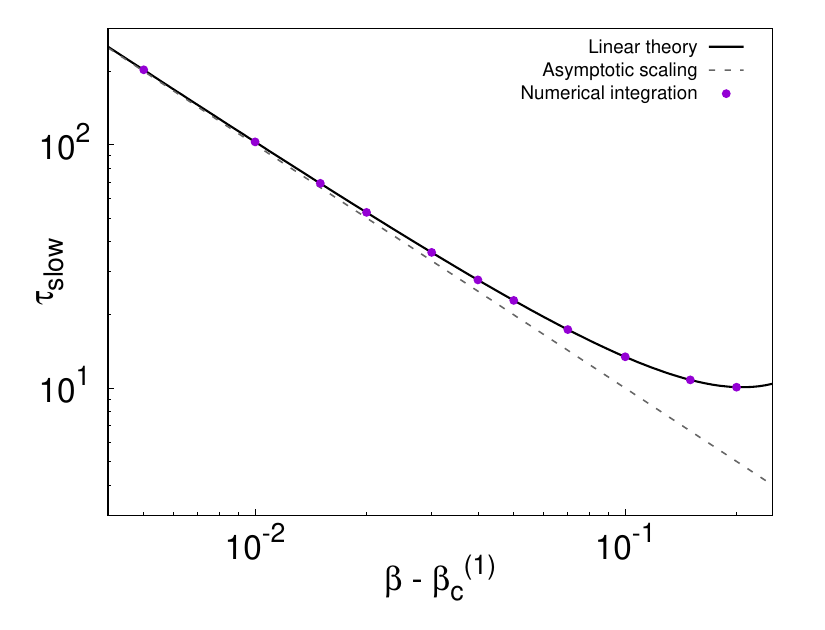}
\end{center}
\caption{Relaxation time $\tau_{\mathrm{slow}}$ as a function of the distance from the first critical threshold, $\beta-\beta_c^{(1)}$, for $\alpha=\mu=\delta=1$, shown on logarithmic scales. Symbols represent relaxation times extracted from the numerical evolution of $A(t)$, while the solid line corresponds to the analytical prediction $\tau_{\mathrm{slow}}=1/|\lambda_{\mathrm{slow}}|$, obtained from the slowest eigenvalue of the Jacobian evaluated at the coexistence stationary state. The dashed line shows the asymptotic prediction $\tau_{\mathrm{slow}}\sim(\beta-\beta_c^{(1)})^{-1}$. The numerical results closely follow the linear theory, demonstrating critical slowing down near the polarization barrier. The numerical procedure is described in Appendix \ref{app:relaxation}.}
\label{fig3}
\end{figure}

Figure \ref{fig3} illustrates  this behavior for $\alpha=\mu=\delta=1$, for which $\beta_c^{(1)}=1/2$. The symbols represent relaxation times extracted from the numerical integration of the full nonlinear equations, whereas the solid line corresponds to the analytical relaxation time obtained from the slow eigenvalue of the Jacobian (see Appendix \ref{app:relax_dyn}). The excellent agreement between the numerical results and the linear theory shows that the long-time dynamics is controlled by this slow mode.

The dashed line represents the asymptotic scaling given by Eq. \eqref{eq:scaling_first}. Close to the critical point, the full linear result approaches this scaling law, while deviations become visible farther from the threshold. As shown in Appendix \ref{app:relaxation}, these deviations can be understood in terms of higher-order corrections to the slow eigenvalue.

Interestingly, critical slowing down is not restricted to the polarization barrier. As demonstrated in Appendix \ref{app:relaxation}, the collective relaxation time also diverges as the second critical threshold is approached from within the coexistence regime, according to
\begin{equation} \label{eq:scaling_second}
\tau_{\rm slow}\sim
\frac{\beta_c^{(2)}+\mu}
{\mu(\beta_c^{(2)}-\beta)}
\end{equation}
\noindent
for $\beta\to\beta_c^{(2)-}$.

Although the two divergences are characterized by the same exponent, their amplitudes are different. In particular, comparing the relaxation times at the same distance $\epsilon$ from the respective critical thresholds, we obtain
\begin{equation}
\lim_{\epsilon\to0^+}
\frac{
\tau_{\rm slow}(\beta_c^{(2)}-\epsilon)}
{\tau_{\rm slow}(\beta_c^{(1)}+\epsilon)}
=
1+\frac{\alpha\delta}{\mu^2}>1.
\label{eq:amplitude_ratio}
\end{equation}
Thus, for the same distance in parameter space from the respective thresholds, the collective relaxation is asymptotically slower near the transition to the alternative-dominated state.

\begin{figure}[t]
\begin{center}
\vspace{6mm}
\includegraphics[width=0.8\textwidth,angle=0]{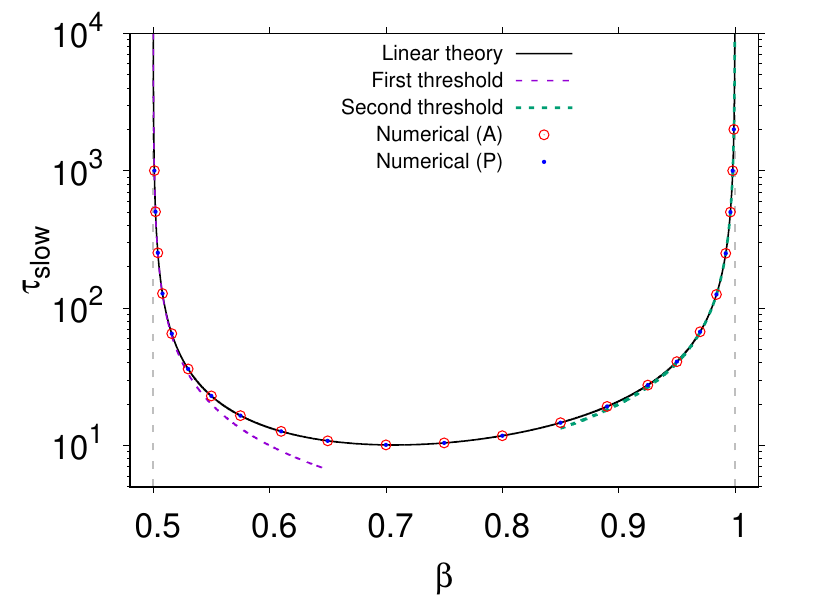}
\end{center}
\caption{Relaxation time $\tau_{\rm slow}$ as a function of the intrinsic growth rate $\beta$ throughout the coexistence regime, for $\alpha=\mu=\delta=1$. The solid line represents the analytical prediction obtained from the slow eigenvalue of the Jacobian, whereas the dashed lines represent the asymptotic scaling laws near the two critical thresholds. The vertical lines indicate the two critical thresholds $\beta_c^{(1)}$ and $\beta_c^{(2)}$, which delimit the coexistence regime. The open and filled symbols correspond to relaxation times independently extracted from the numerical integration of $A(t)$ and $P(t)$, respectively. Their agreement confirms the collective nature of the slow relaxation mode. Notice the divergence of the relaxation time at both critical thresholds and the existence of an intermediate region of faster relaxation. The numerical procedure is described in Appendix \ref{app:relaxation}.}
\label{fig4}
\end{figure}

Figure \ref{fig4} shows the collective relaxation time throughout the coexistence regime for $\alpha=\mu=\delta=1$. In addition to the analytical prediction and the asymptotic scaling laws near the two critical thresholds, we present relaxation times independently extracted from the numerical evolution of $A(t)$ and $P(t)$.

The numerical estimates obtained from the two dynamical variables are practically indistinguishable and agree with the analytical prediction. This result confirms that the slow relaxation is a collective property of the coupled system, rather than a characteristic of the alternative political support alone. The numerical procedure is described in Appendix \ref{app:relaxation}.

Another interesting feature of Fig. \ref{fig4} is the presence of a minimum in the relaxation time at an intermediate value of $\beta$. For the parameter values considered, this minimum occurs around $\beta\simeq0.70$. The coexistence regime is therefore dynamically heterogeneous: a region of relatively fast collective relaxation is bounded by two regions of increasingly slow dynamics associated with the critical thresholds.

Exactly at the critical thresholds, the exponential relaxation described by the linearized dynamics is replaced by an algebraic decay. As demonstrated in Appendix \ref{app:critical}, the nonlinear dynamics along the center manifold leads to $A(t)\sim t^{-1}$ and $P_1^*-P(t)\sim t^{-1}$ at $\beta=\beta_c^{(1)}$, and $1-A(t)\sim t^{-1}$ and $P(t)\sim t^{-1}$ at $\beta=\beta_c^{(2)}$, for interior initial conditions.

These results provide a complementary characterization of the critical dynamics: while the characteristic relaxation time diverges as either threshold is approached, the relaxation becomes algebraic exactly at criticality.

Since electoral campaigns take place over finite time horizons, the divergence of the relaxation time near the critical thresholds may have relevant electoral implications. This motivates a more detailed investigation of the transient dynamics and its dependence on the initial configuration of the electoral system.

To investigate the transient dynamics, we first notice that initial growth and asymptotic viability are not necessarily equivalent. From Eq. \eqref{eq1}, we obtain
\begin{equation}
\left.\frac{1}{A}\frac{dA}{dt}\right|_{t=0}
=\beta(1-A_0)-\delta P_0,
\end{equation}
where $A_0=A(0)$ and $P_0=P(0)$. Thus, for $0<A_0<1$, the alternative initially grows if
\begin{equation}
\beta>\beta_{\rm initial}
\equiv\frac{\delta P_0}{1-A_0}.
\end{equation}
Unlike the polarization barrier $\beta_c^{(1)}$, this threshold explicitly depends on the initial configuration of the electoral system. For an initially marginal alternative ($A_0\ll1$), we obtain
\begin{equation}
\frac{\beta_{\rm initial}}{\beta_c^{(1)}}
\simeq\frac{P_0}{P_1^*}.
\end{equation}

Two particularly interesting situations arise from the comparison between these thresholds. For
\begin{equation}
\beta_{\rm initial}<\beta<\beta_c^{(1)},
\end{equation}
the alternative initially grows despite being asymptotically nonviable. Its electoral support must therefore exhibit a maximum at a finite time. Conversely, for
\begin{equation}
\beta_c^{(1)}<\beta<\beta_{\rm initial},
\end{equation}
\noindent
an asymptotically viable alternative experiences an initial decline. If $A_0<A^*$, this decline must eventually be followed by a recovery.

\begin{figure}[thb]
\begin{center}
\vspace{6mm}
\includegraphics[width=0.9\textwidth,angle=0]{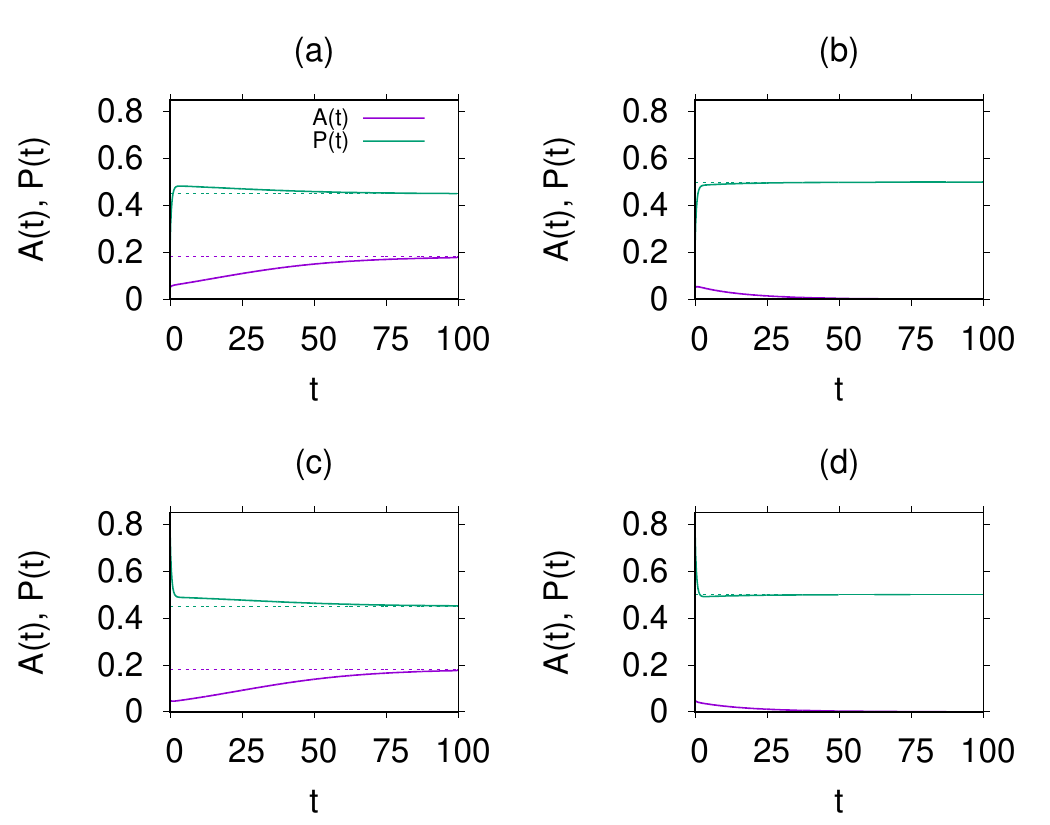}
\end{center}
\caption{Time evolution of the alternative political support $A(t)$ and polarization $P(t)$ for $\alpha=\mu=\delta=1$ and $A_0=0.05$. We consider (a) $\beta=0.55$ and $P_0=0.20$, (b) $\beta=0.45$ and $P_0=0.20$, (c) $\beta=0.55$ and $P_0=0.80$, and (d) $\beta=0.45$ and $P_0=0.80$. The horizontal dashed lines indicate the corresponding stationary values.}
\label{fig5}
\end{figure}

These behaviors are illustrated in Fig. \ref{fig5} for $\alpha=\mu=\delta=1$ and $A_0=0.05$, considering $\beta=0.45$ and $0.55$, and initial polarization levels $P_0=0.20$ and $0.80$. Although the asymptotic regime is uniquely determined by the model parameters for interior initial conditions (see Appendix \ref{app:global}), the transient trajectories may differ substantially. Initial growth or decline is therefore not, by itself, a reliable indicator of long-term viability.

Although barely visible on the time scale of Fig. \ref{fig5}, the alternative support in panel (b) initially increases by approximately $7\%$ before declining towards extinction, whereas in panel (c) it initially decreases by approximately $10\%$ before recovering towards its stationary value. These nonmonotonic behaviors are consistent with the analytical conditions derived above.

This distinction becomes particularly relevant in electoral processes of finite duration. Consider two independent realizations of the model, denoted by I and II, with identical initial support but satisfying
\begin{equation}
\dot A_{\rm I}(0)>0,\qquad
\dot A_{\rm II}(0)<0,
\end{equation}
and
\begin{equation}
A_{\rm I}^*=0<A_{\rm II}^*.
\end{equation}
Since initially $A_{\rm I}(t)>A_{\rm II}(t)$, whereas the asymptotic ordering is reversed, there must exist a first positive crossing time $T_{\times}$, defined by
\begin{equation}
A_{\rm I}(T_{\times})=A_{\rm II}(T_{\times}).
\end{equation}
For an electoral campaign ending at a time $0<T<T_{\times}$, the asymptotically nonviable alternative exhibits higher electoral support than the viable one.

\begin{figure}[t]
\begin{center}
\vspace{6mm}
\includegraphics[width=0.7\textwidth,angle=0]{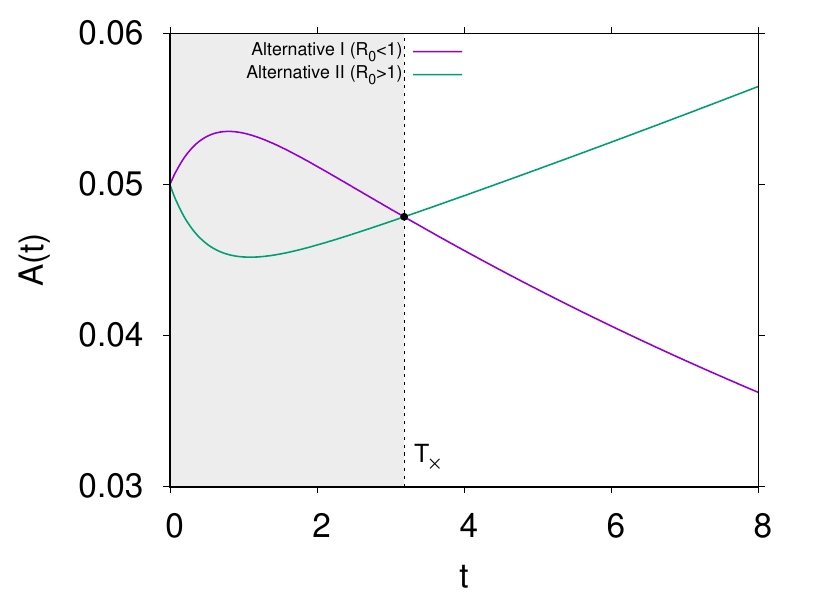}
\end{center}
\caption{Temporal evolution of the alternative support for two independent realizations of the model with $\alpha=\mu=\delta=1$ and $A_0=0.05$. Alternative I corresponds to $\beta=0.45$ and $P_0=0.20$, whereas alternative II corresponds to $\beta=0.55$ and $P_0=0.80$. The vertical dashed line indicates the crossing time $T_{\times}\simeq3.1843$. The shaded region highlights the time interval during which the asymptotically nonviable alternative exhibits higher electoral support than the asymptotically viable one.}
\label{fig6}
\end{figure}

Figure \ref{fig6} illustrates this phenomenon for $\alpha=\mu=\delta=1$ and $A_0=0.05$, considering $(\beta,P_0)=(0.45,0.20)$ for alternative I and $(\beta,P_0)=(0.55,0.80)$ for alternative II. Notice that these trajectories represent independent electoral scenarios rather than direct competition within the same system.

Taken together, these results distinguish three aspects of alternative political dynamics: initial growth, asymptotic viability, and finite-time electoral performance. The critical slowing down identified above further emphasizes this distinction, since collective electoral reorganization may occur over time scales longer than the available campaign period. Consequently, asymptotic viability does not necessarily translate into electoral success within a finite time horizon.

The robustness of the polarization barrier with respect to the specific functional forms of the coupling terms is investigated in Appendix \ref{robust_polar_barrier}. We show that the existence of a polarization barrier and the associated invasion criterion are preserved under more general nonlinear couplings. However, the ordering of the two stability thresholds, and consequently the phase structure of the model, may depend on the particular functional forms adopted.

\section{Discussion}

One of the main implications of the model concerns the distinction between potential support for a political alternative and its dynamical viability. The polarization barrier identified in Section 3 provides a possible mechanism through which an electoral system can remain polarized despite an underlying demand for political change.

This interpretation has a natural connection with the literature on strategic voting. Voters may prefer an alternative political force while nevertheless supporting one of the dominant competitors to avoid a wasted vote or to prevent
the victory of their least-preferred major candidate. Conversely, some voters may knowingly support nonviable alternatives for expressive, protest, or long-term strategic reasons \cite{kroeber2020}. Empirical studies indicate that polarization can reinforce strategic-voting incentives, increasing the pressure on supporters of less competitive alternatives \cite{goff2019,down2025}.

From this perspective, the recurrent difficulties faced by alternative political forces need not be attributed exclusively to candidate quality or campaign-specific circumstances. They may also reflect a collective coordination problem in which the polarized environment inhibits the conversion of potential support into dynamically sustainable electoral support. Although latent political demand is not explicitly modeled as a separate dynamical variable, the proposed framework provides a possible mechanism for interpreting this distinction.


The Brazilian presidential election provides an illustrative example of the distinction between latent electoral demand and the dynamical viability of a political alternative. In May 2026, survey data indicated that approximately $32\%$ of Brazilian voters identified themselves as politically independent, whereas the two leading candidates together concentrated about $73\%$ of voting intentions \cite{datafolha2026}. This concentration became even more pronounced in the first round of the presidential election, held in October 2026. According to official data from the Brazilian Superior Electoral Court (TSE), the two leading candidates, Fl\'avio Bolsonaro and Luiz In\'acio Lula da Silva, received together approximately $92.2\%$ of the valid votes, while all other candidates combined obtained only $7.8\%$ \cite{TSE2026}. Although political independence does not necessarily translate into support for a third political force, these figures illustrate a central distinction emphasized by the present framework: the existence of a sizeable electorate not identified with either dominant pole does not necessarily imply that an alternative political force is dynamically capable of converting this potential space into effective electoral support.

Within the language of the model, such a situation should not be interpreted as evidence that the parameter $\beta$ is necessarily large simply because a substantial fraction of voters expresses distance from the dominant poles. The parameter $\beta$ represents the effective capacity of an alternative to mobilize and expand its support, whereas its growth from a marginal state also depends on whether this capacity is sufficient to overcome the polarization barrier, $\beta_c^{(1)}=\delta P_1^*$. A political system may therefore contain a substantial pool of potentially receptive voters while alternative candidates remain below the dynamical threshold required for sustained growth.

Strategic voting provides one plausible mechanism contributing to this discrepancy. In a strongly polarized contest, voters who are dissatisfied with both dominant poles may nevertheless support one of them if their priority becomes preventing the victory of the other. Thus, political independence, dissatisfaction with the dominant alternatives, and effective electoral support for a third option represent distinct quantities. The Brazilian example illustrates why this distinction may be important: a large potential constituency outside the dominant political identities can coexist with an electoral competition that remains strongly concentrated around two poles.


The United States provides a particularly clear illustration of the mechanism associated with the parameter $\delta$. Despite recurrent dissatisfaction with the two major parties and periodic interest in third-party candidates, the strongly bipolar structure of presidential competition creates substantial incentives for strategic coordination. Goff and Lee \cite{goff2019}, analyzing U.S. presidential elections, showed that polarization can increase the perceived cost of voting for a third-party candidate because such a vote may contribute to the victory of the voter's least-preferred major-party candidate. In the language of the present model, this mechanism provides a possible microscopic interpretation of the coupling term $-\delta PA$: polarization does not merely characterize the political environment, but can be translated into strategic-voting pressure that suppresses effective support for an alternative. The U.S. case therefore illustrates how a large value of the effective polarization barrier $\delta P_1^*$ may coexist with recurrent demand for political alternatives.


France provides a different illustration of the dynamics considered here. The 2017 presidential election represented a major disruption of the previously established bipolar structure of French party competition, with the emergence of Emmanuel Macron challenging the traditional left-right configuration and opening the possibility of a new multipolar political system \cite{elgie2018}. This transformation proved to be more than a temporary electoral episode: the 2022 presidential and parliamentary elections confirmed a durable reconfiguration of the French political space, characterized by the continued weakness of the former mainstream parties and increasing electoral fragmentation \cite{durovic2023}. At the same time, the French two-round electoral system creates a particular interplay between expressive and strategic voting. Experimental evidence from the 2017 presidential election shows that voters may face a trade-off between supporting their genuinely preferred candidate and attempting to influence which candidates reach the second round, although strategic voting was found to remain relatively limited in that election \cite{baujard2022}. From the perspective of the present model, the French experience illustrates how the emergence of a viable alternative can be associated with a broader reorganization of an established bipolar configuration, while also emphasizing that the effective strength of strategic-voting pressure, and therefore the interpretation of the parameter $\delta$, may depend strongly on the institutional structure of the electoral system.

Recent computational approaches to the analysis of political discourse may provide complementary tools for the empirical characterization of the macroscopic variables considered here. For instance, Belcastro et al. \cite{Belcastro2026} developed an AI-based methodology for the large-scale analysis of voter preferences, political attitudes and their underlying motivations using social media data. Similar approaches, combined with longitudinal electoral surveys, could assist in constructing empirical indicators of alternative support and intergroup antagonism. Such indicators would provide a possible starting point for future empirical investigations of the proposed dynamical framework, although the representativeness of social media data and their relationship to the macroscopic variables would require careful assessment.

From the perspective of empirical calibration, an important property of the model is that a simultaneous rescaling of all dynamical parameters, $(\alpha,\beta,\delta,\mu)\rightarrow (k\alpha,k\beta,k\delta,k\mu)$, with $k>0$, leaves the stationary solutions and the dimensionless viability criterion unchanged, while rescaling all characteristic relaxation times by a factor $1/k$. Consequently, electoral systems with similar stationary configurations may exhibit substantially different temporal dynamics. Stationary observations alone are therefore insufficient to determine the individual dynamical rates. Estimating these parameters would require longitudinal measurements of alternative support and political polarization, together with an assessment of their statistical uncertainties. A possible calibration procedure would consist in jointly fitting the numerical solutions of Eqs. \eqref{eq1} and \eqref{eq2} to longitudinal observations of both variables through a weighted least-squares approach, accounting for the uncertainties associated with the empirical measurements.

The model also provides potentially testable dynamical predictions. For instance, Eq. \eqref{eq1} implies that the relative growth rate of an alternative is given by $d\ln A/dt=\beta(1-A)-\delta P$. In the limit of small alternative support ($0<A\ll 1$), this expression reduces to $d\ln A/dt\simeq\beta-\delta P$, predicting an approximately linear decrease of the relative growth rate with increasing polarization, provided that the dynamical parameters remain approximately constant. Other predictions include the increase of relaxation times near the critical thresholds and the possible reversal of the relative performance of alternatives over different time horizons. Longitudinal electoral data could therefore be used not only to estimate the model parameters but also to assess the validity of its underlying mechanisms. The electoral examples discussed above should, however, be regarded as qualitative illustrations rather than empirical validation of these predictions.


\section{Final Remarks}

In this work, we proposed a minimal dynamical framework to investigate the viability of alternative political forces in polarized electoral systems. Rather than treating polarization as a fixed external condition or as a quantity derived from an underlying distribution of individual opinions, we considered it as a macroscopic dynamical variable that coevolves with the support for an alternative political force. This formulation provides a simple setting in which the feedback between political polarization and electoral competition can be studied analytically.

Despite involving only two coupled nonlinear equations, the model displays three distinct stationary regimes separated by two critical thresholds. The first threshold defines a polarization barrier that an initially marginal alternative must overcome to invade the polarized stationary state. The existence of such a barrier is preserved under more general nonlinear coupling functions, although the detailed phase structure may depend on their specific forms.

The temporal dynamics adds another dimension to this picture. Both critical thresholds are associated with a divergence of the characteristic relaxation time, whereas the approach to the stationary states becomes algebraic at criticality. Because of the coupling between the two dynamical variables, the slow relaxation mode generally affects both alternative support and political polarization. Consequently, proximity to a critical threshold affects not only the asymptotic configuration of the system but also the time required to approach it.

Our analysis of transient trajectories reveals a further distinction between asymptotic viability and electoral performance over finite time horizons. Depending on the initial political environment, a nonviable alternative may experience transient growth, whereas an asymptotically viable one may initially lose support. Moreover, a nonviable alternative may temporarily outperform a viable one. Thus, overcoming the polarization barrier does not necessarily imply favorable electoral performance within a finite campaign period.

The present framework is deliberately minimal and should therefore be regarded as a coarse-grained description of a possible collective mechanism rather than a quantitative model of any particular electoral system. Several ingredients have been neglected, including explicit competition among multiple alternative forces, heterogeneous voter populations, stochastic fluctuations, network structure, time-dependent campaign effects and institutional differences between electoral systems. Furthermore, the model does not explicitly distinguish latent demand for political change from actual electoral support. Incorporating some of these mechanisms, together with empirical estimation of the relevant dynamical parameters, represents a natural direction for future work.

Ultimately, the main contribution of the model is to show how the interplay between political polarization and alternative electoral support can generate critical thresholds, distinct collective regimes and a separation between asymptotic viability and finite-time performance. From a complex-systems perspective, this provides a simple example of how nontrivial macroscopic behavior can emerge from a minimal nonlinear feedback between collective variables, without requiring such behavior to be imposed explicitly in the dynamical rules.

\appendix
\setcounter{section}{0}

\section{Stability analysis}
\label{stability}

\subsection{Local stability analysis}
\label{local_stability}

We begin the stability analysis with the absence of an alternative political force solution, given by $(A_{1}^{*},P_{1}^{*}) = \left(0,\frac{\alpha}{\alpha + \mu}\right)$. For this solution, the Jacobian matrix, Eq. \eqref{eq11}, can be written as
$$
J_1^{*}=J(A_1^{*},P_1^{*})=
\begin{pmatrix}
\displaystyle \beta-\beta_c^{(1)} & 0\\[8pt]
\displaystyle -\alpha\left(1-\frac{\beta_c^{(1)}}{\delta}\right) & -\alpha-\mu
\end{pmatrix}\ ,
$$
where $\beta_c^{(1)} = \frac{\alpha\delta}{\alpha+\mu}$. The eigenvalues of $J_1^{*}$ are obtained from $\det(J_1^{*}-\lambda I)=0$, which yields
\begin{eqnarray*}
\lambda_1 &=&\beta-\beta_c^{(1)}\\
\lambda_2 &=&-(\alpha+\mu).
\end{eqnarray*}

Since $\lambda_2<0$ for all positive parameter values, the local stability of the polarized stationary state is determined by the sign of $\lambda_1$. For $\beta<\beta_c^{(1)}$, both eigenvalues are negative and the polarized state is a locally asymptotically stable node. For $\beta>\beta_c^{(1)}$, the eigenvalues have opposite signs and this stationary state becomes a saddle point.

In the latter case, the stable eigendirection is parallel to the invariant boundary $A=0$, whereas perturbations involving a small positive alternative support can grow. At $\beta=\beta_c^{(1)}$, one eigenvalue vanishes while the other remains strictly negative. The polarized stationary state is therefore nonhyperbolic, and its stability at the critical threshold cannot be determined solely from the linearized dynamics. The corresponding nonlinear dynamics will be investigated in Appendix \ref{app:critical}.

We can now analyze the coexistence state given by $(A_{2}^{*},P_{2}^{*}) = \left(1 - \frac{\delta\alpha - \mu\beta}{\beta\alpha},1 - \frac{\mu\beta}{\delta\alpha}\right)$. To simplify the calculations, we will write $(A_{2}^{*},P_{2}^{*})$ in terms of $R_0$, defined in Eq. \eqref{eq9}, so we obtain
\begin{align*}
A_2^{*}=1-\frac{\alpha\delta-\mu\beta}{\alpha\beta}=-\frac{\delta}{\beta}(1-R_0)
\end{align*}
Similarly,
\begin{align*}
P_2^{*}=1-\frac{\beta\mu}{\alpha\delta}=1-R_0+\frac{\beta}{\delta}
\end{align*}

Using these two expressions in the first row of the Jacobian matrix, while retaining the original expressions in the second row, we obtain
\begin{equation*}
J_2^{*}=\begin{pmatrix}
\delta(1-R_0) & \dfrac{\delta^2(1-R_0)}{\beta}\\[8pt]
-\dfrac{\beta\mu}{\delta} & -\dfrac{\alpha\delta}{\beta}
\end{pmatrix}
\end{equation*}
The eigenvalues $\lambda_1$ and $\lambda_2$ obey to
\begin{align*}
\lambda_1\lambda_2 &= \det(J_2^{*}) = \delta(1-R_0)\left(\mu-\frac{\alpha\delta}{\beta}\right),\\
\lambda_1+\lambda_2 &= \operatorname{tr}(J_2^{*}) =\delta\left(1-R_0-\frac{\alpha}{\beta}\right).
\end{align*}

Thus, this solution is asymptotic stable for $R_0 > 1$, i.e. $\beta \geq \beta_c^{(1)}$, since $\mu<\alpha\delta/\beta$, leading to a second threshold $\beta_c^{(2)}=\frac{\alpha\delta}{\mu}$. Thus, the coexistence state is stable in the region $\beta_c^{(1)} < \beta < \beta_c^{(2)}$.

Furthermore, the eigenvalues of the Jacobian at the coexistence stationary state are always real. Indeed, since all parameters are positive and $A_2^*>0$, the Jacobian can be written as
\begin{equation*}
J_2^*=
\begin{pmatrix}
-a & -b\\
-c & -d
\end{pmatrix},
\end{equation*}
\noindent
with $a,b,c,d>0.$ The discriminant of the characteristic equation is therefore
\begin{equation}
\Delta =
[\operatorname{Tr}(J_2^*)]^2-4\det(J_2^*)
=(a-d)^2+4bc>0.
\end{equation}
Thus, both eigenvalues are real. Since the trace is negative and the determinant is positive throughout the coexistence regime, both eigenvalues are strictly negative, confirming the asymptotic stability of this stationary state.

The coexistence stationary state is therefore a locally asymptotically stable node throughout its open interval of physical existence, $\beta_c^{(1)}<\beta<\beta_c^{(2)}$. At the boundaries of this interval, however, the determinant of the Jacobian vanishes. In particular, as $\beta\to\beta_c^{(1)+}$, we have $\det(J_2^*)\to 0$ and $\mathrm{Tr}(J_2^*)\to-(\alpha+\mu)$. Thus, the two eigenvalues approach zero and $-(\alpha+\mu)$, respectively.

Similarly, as $\beta\to\beta_c^{(2)-}$, we obtain $\det(J_2^*)\to 0$ and $\mathrm{Tr}(J_2^*)\to-(\beta_c^{(2)}+\mu)$. In this case, the eigenvalues approach zero and $-(\beta_c^{(2)}+\mu)$, respectively.

These results reveal that the coexistence stationary state becomes nonhyperbolic at both critical thresholds. In both cases, one eigenvalue vanishes while the other remains strictly negative. As discussed in Appendix \ref{app:relax_dyn}, this spectral structure is responsible for the emergence of critical slowing down near both boundaries of the coexistence regime.

Finally, the stability for the non-polarized solution $\left(A_{3}^{*},P_{3}^{*}\right) = (1,0)$. The Jacobian matrix for this case is
\begin{equation*}
J_3^{*}=\begin{pmatrix}
-\beta & -\delta\\[8pt]
-\alpha & -\mu
\end{pmatrix}\ ,
\end{equation*}

The determinant and trace of this Jacobian are given by
\begin{equation}
\det(J_3^*)=\beta\mu-\alpha\delta
=\mu(\beta-\beta_c^{(2)}),
\end{equation}
and
\begin{equation}
\mathrm{Tr}(J_3^*)=-(\beta+\mu),
\end{equation}
respectively. The corresponding eigenvalues are
\begin{equation}
\lambda_{\pm}
=-\frac{\beta+\mu}{2}
\pm\frac{1}{2}
\sqrt{(\beta-\mu)^2+4\alpha\delta}.
\end{equation}

Since the discriminant is strictly positive, both eigenvalues are real. For $\beta<\beta_c^{(2)}$, the determinant is negative and the alternative-dominated stationary state is a saddle point. For $\beta>\beta_c^{(2)}$, the determinant is positive and the trace is negative, implying that both eigenvalues are negative. The alternative-dominated state is therefore a locally asymptotically stable node.

At $\beta=\beta_c^{(2)}$, the eigenvalues reduce to
\begin{equation}
\lambda_+=0,
\qquad
\lambda_-=-(\beta_c^{(2)}+\mu).
\end{equation}
\noindent
The stationary state is thus nonhyperbolic at the second critical threshold, and its stability at this point requires a nonlinear analysis, as presented in Appendix \ref{app:critical}.

The local stability analysis thus identifies three distinct parameter regimes, each characterized by a single locally asymptotically stable stationary state away from the critical thresholds. As $\beta$ increases, stability is transferred from the polarized state to the coexistence state at $\beta_c^{(1)}$, and subsequently from the coexistence state to the alternative-dominated state at $\beta_c^{(2)}$.

Although these results establish the local stability of the stationary solutions, they do not by themselves guarantee convergence from arbitrary initial conditions within the physical domain. Furthermore, at both critical thresholds, the vanishing eigenvalue prevents a complete characterization of stability based solely on the linearized dynamics. These two issues are addressed in the following subsections, where we investigate the global dynamics and the nonlinear behavior at the critical thresholds, respectively.


\subsection{Global dynamics}
\label{app:global}

The local stability analysis does not necessarily guarantee convergence from arbitrary initial conditions. To investigate the global dynamics, we first note that the physical domain $\Omega=[0,1]\times[0,1]$ is positively invariant, since
\begin{equation}
\begin{aligned}
\left.\dot A\right|_{A=0}&=0, \qquad
\left.\dot A\right|_{A=1}=-\delta P\leq 0,\\
\left.\dot P\right|_{P=0}&=\alpha(1-A)\geq 0,\qquad
\left.\dot P\right|_{P=1}=-\mu<0.
\end{aligned}
\end{equation}
In particular, the boundary $A=0$ is invariant, and trajectories starting on this boundary converge to the polarized stationary state for any value of $\beta$.

Writing the dynamical equations as $\dot A=f(A,P)$ and $\dot P=g(A,P)$, we consider the Dulac function $B(A,P)=1/A$. In the interior of $\Omega$, we obtain
\begin{equation}
\frac{\partial(Bf)}{\partial A}
+\frac{\partial(Bg)}{\partial P}
=-\beta-\frac{\alpha(1-A)+\mu}{A}<0.
\end{equation}
Therefore, the Bendixson-Dulac criterion excludes periodic orbits in the interior of the physical domain.

To establish global convergence, we introduce the auxiliary variable $x=1-A$, yielding
\begin{equation}
\begin{aligned}
\dot x&=(1-x)(\delta P-\beta x),\\
\dot P&=\alpha x(1-P)-\mu P.
\end{aligned}
\end{equation}
Since the off-diagonal elements of the Jacobian are nonnegative, the transformed system is cooperative and its flow preserves the componentwise ordering of initial conditions \cite{Smith1995}.

Along the polarization nullcline $P=H(x)=\alpha x/(\alpha x+\mu)$, we have
\begin{equation}
\dot x=x(1-x)Q(x),
\end{equation}
where
\begin{equation}
Q(x)=\frac{\alpha\delta}{\alpha x+\mu}-\beta.
\end{equation}
The function $Q(x)$ is strictly decreasing, with $Q(0)=\beta_c^{(2)}-\beta$ and $Q(1)=\beta_c^{(1)}-\beta$.

For $\beta\leq\beta_c^{(1)}$, a trajectory starting at $(s,H(s))$, with $s>0$ sufficiently small, is componentwise nondecreasing and converges to $(1,H(1))$. The trajectory starting at $(1,1)$ converges to the same equilibrium. By order preservation, any interior trajectory bounded between these two solutions also converges to the polarized stationary state.

For $\beta>\beta_c^{(1)}$, we use the inequality
\begin{equation}
\dot P\leq\alpha-(\alpha+\mu)P,
\end{equation}
which implies $\limsup_{t\to\infty}P(t)\leq H(1)$. Since $\beta/\delta>H(1)$, any interior trajectory can, after a sufficiently long time, be bounded from above by a state $(u,p)$ satisfying $u<1$ and $H(1)<p<\min\{1,\beta/\delta\}$, with $u>\delta p/\beta$. Both components of the vector field are negative at this upper state, so the corresponding trajectory is componentwise nonincreasing.

In the coexistence regime, a lower bounding trajectory can again be constructed from $(s,H(s))$ with $s>0$ sufficiently small. Both bounding trajectories converge to the unique interior stationary state. For $\beta\geq\beta_c^{(2)}$, the upper bounding trajectory converges instead to $(0,0)$, which also provides a lower bound for all trajectories.

Consequently, returning to the original variables, all interior trajectories satisfy
\begin{equation}
\lim_{t\to\infty}(A(t),P(t))=
\begin{cases}
(A_1^*,P_1^*), & \beta\leq\beta_c^{(1)},\\
(A_2^*,P_2^*), &
\beta_c^{(1)}<\beta<\beta_c^{(2)},\\
(A_3^*,P_3^*), & \beta\geq\beta_c^{(2)}.
\end{cases}
\end{equation}

The exceptions to this convergence are associated with the invariant boundary $A=0$ and the stationary point $(1,0)$, which remains stationary even when unstable. All other boundary initial conditions enter the interior for positive times.

Thus, the asymptotic regime is uniquely determined by the model parameters for interior initial conditions, although the transient dynamics may depend strongly on the initial state.


\subsection{Nonlinear dynamics at the critical thresholds}
\label{app:critical}

At both critical thresholds, one eigenvalue of the Jacobian vanishes, and the linear stability analysis is insufficient to characterize the local nonlinear dynamics. We therefore investigate the reduced dynamics along the corresponding center manifolds.

At the first critical threshold, $\beta=\beta_c^{(1)}$, we introduce the perturbations $a=A$ and $p=P-\alpha/(\alpha+\mu)$. The dynamical equations become
\begin{equation}
\begin{aligned}
\dot a&=-\beta_c^{(1)}a^2-\delta ap,\\
\dot p&=-\frac{\alpha\mu}{\alpha+\mu}a
-(\alpha+\mu)p+\alpha ap.
\end{aligned}
\end{equation}
The center manifold is tangent to the eigenvector associated with the vanishing eigenvalue, yielding
\begin{equation}
p=-\frac{\alpha\mu}{(\alpha+\mu)^2}a
+\mathcal{O}(a^2).
\end{equation}
Substituting this expression into the equation for $a$, we obtain
\begin{equation}
\dot a=-g_1a^2+\mathcal{O}(a^3),
\qquad
g_1=\frac{\alpha^2\delta}{(\alpha+\mu)^2}>0.
\end{equation}
To leading order, the solution is
\begin{equation}
a(t)\simeq\frac{a_0}{1+g_1a_0t}.
\end{equation}
Consequently, for interior trajectories, the asymptotic behavior at the first critical threshold is characterized by
\begin{equation}
A(t)\sim\frac{1}{g_1t},
\qquad
P_1^*-P(t)\sim\frac{\mu}{\alpha\delta t}.
\end{equation}

At the second critical threshold, $\beta=\beta_c^{(2)}$, we introduce $x=1-A$ and $p=P$, such that
\begin{equation}
\begin{aligned}
\dot x&=(1-x)(\delta p-\beta_c^{(2)}x),\\
\dot p&=\alpha x-\mu p-\alpha xp.
\end{aligned}
\end{equation}
In this case, we expand the center manifold as
\begin{equation}
p=h(x)=c_1x+c_2x^2+\mathcal{O}(x^3).
\end{equation}
The tangency condition gives $c_1=\alpha/\mu$, whereas the invariance condition $h'(x)\dot x=\dot p$ yields
\begin{equation}
c_2=-\frac{\alpha^2}
{\mu(\mu+\beta_c^{(2)})}.
\end{equation}
The reduced dynamics is therefore given by
\begin{equation}
\dot x=-g_2x^2+\mathcal{O}(x^3),
\qquad
g_2=\frac{\alpha\beta_c^{(2)}}
{\mu+\beta_c^{(2)}}>0.
\end{equation}
Thus, for interior trajectories, we obtain
\begin{equation}
1-A(t)\sim\frac{1}{g_2t},
\qquad
P(t)\sim
\frac{\mu+\beta_c^{(2)}}
{\mu\beta_c^{(2)}t}.
\end{equation}

These results establish the local asymptotic stability of the critical stationary states relative to the physical domain. Moreover, for interior initial conditions, the relaxation towards the stationary state at both critical thresholds is algebraic rather than exponential, with a temporal decay exponent equal to unity.

Importantly, both dynamical variables participate in the algebraic relaxation, reflecting the collective nature of the critical mode. This behavior is consistent with the divergence of the relaxation time near the critical thresholds, as discussed in Appendix \ref{app:relax_dyn}.

In the vicinity of the critical thresholds, the leading-order reduced equations can be written as
\begin{equation}
\dot a\simeq
(\beta-\beta_c^{(1)})a-g_1a^2
\end{equation}
and
\begin{equation}
\dot x\simeq
\frac{\mu}{\mu+\beta_c^{(2)}}
(\beta_c^{(2)}-\beta)x-g_2x^2,
\end{equation}
respectively. These reduced equations have the normal form of transcritical bifurcations, consistent with the exchange of stability between the stationary branches identified in Appendix \ref{local_stability}.


\section{Relaxation dynamics}
\label{app:relax_dyn}

\subsection{Relaxation dynamics near the polarized state}

We briefly analyze the characteristic time scales
associated with the relaxation dynamics of the model. We first consider the polarized stationary state,
\begin{equation} \label{apB_1}
(A_1^*,P_1^*)=
\left(0,\frac{\alpha}{\alpha+\mu}\right).
\end{equation}

Along the invariant boundary $A=0$, the polarization dynamics reduces to
\begin{equation} \label{apB_2}
\frac{dP}{dt}=\alpha-(\alpha+\mu)P.
\end{equation}
A direct integration of Eq. \eqref{apB_2} yields
\begin{equation} 
P(t)=P_1^*+(P_0-P_1^*)e^{-t/\tau_P},
\end{equation}
where
\begin{equation}
\tau_P=\frac{1}{\alpha+\mu}.
\end{equation}
Thus, in the absence of an alternative political force, polarization relaxes exponentially towards its stationary value over a finite characteristic time scale.

To investigate the coupled relaxation dynamics, we introduce small perturbations $A(t)=a(t)$ and $P(t)=P_1^*+p(t)$. The linearized equations are
\begin{eqnarray}
\dot a & = & (\beta-\beta_c^{(1)})a,\\
\dot p & = & -\frac{\alpha\mu}{\alpha+\mu}a
-(\alpha+\mu)p.
\end{eqnarray}

For convenience, we define $r=\beta-\beta_c^{(1)}$, $k=\alpha+\mu$ and
$c=\alpha\mu/(\alpha+\mu)$. The solution of the linearized system, for $r\neq -k$, is given by $a(t)=a_0e^{rt}$ and $p(t)=\left(p_0+\frac{ca_0}{k+r}\right)e^{-kt}-\frac{ca_0}{k+r}e^{rt}$.

These expressions reveal that the polarization dynamics generally contains contributions from both eigenmodes. In particular, sufficiently close to the first critical threshold within the polarized regime, the two characteristic time scales are
\begin{equation}
\tau_{\rm fast}=\frac{1}{\alpha+\mu},
\qquad
\tau_{\rm slow}=
\frac{1}{\beta_c^{(1)}-\beta}.
\end{equation}

While the fast time scale remains finite, the slow time scale diverges as $\beta\to\beta_c^{(1)-}$. For perturbations involving a nonzero alternative support ($a_0\neq0$), both dynamical variables participate in the slow relaxation.

The separation of time scales near the polarization barrier should therefore be understood in terms of fast and slow dynamical modes, rather than as a separation between the characteristic evolution times of the two individual variables.


\subsection{Critical slowing down in the coexistence regime}
\label{app:relaxation}

To characterize the relaxation dynamics within the coexistence regime, $\beta_c^{(1)}<\beta<\beta_c^{(2)}$, we linearize the system around the coexistence stationary solution
\begin{equation}
A_2^*=1+\frac{\mu}{\alpha}-\frac{\delta}{\beta},
\qquad
P_2^*=1-\frac{\beta\mu}{\alpha\delta}.
\end{equation}
Introducing small perturbations
\begin{equation}
A(t)=A_2^*+a(t),\qquad
P(t)=P_2^*+p(t),
\end{equation}
their linearized dynamics can be written as
\begin{equation}
\frac{d}{dt}
\begin{pmatrix}
a\\
p
\end{pmatrix}
=
J^*
\begin{pmatrix}
a\\
p
\end{pmatrix},
\end{equation}
where
\begin{equation}
J^*=
\begin{pmatrix}
-\beta A_2^* & -\delta A_2^*\\
-\dfrac{\beta\mu}{\delta} &
-\dfrac{\alpha\delta}{\beta}
\end{pmatrix}.
\end{equation}

The two eigenvalues are
\begin{equation}
\lambda_{\pm}=
\frac{1}{2}
\left[
\mathrm{Tr}(J^*)\pm
\sqrt{\mathrm{Tr}(J^*)^2-4\det(J^*)}
\right],
\end{equation}
with
\begin{equation}
\mathrm{Tr}(J^*)=
-\beta A_2^*-\frac{\alpha\delta}{\beta},
\end{equation}
and
\begin{equation}
\det(J^*)=A_2^*(\alpha\delta-\beta\mu).
\end{equation}

As shown in Appendix \ref{local_stability}, both eigenvalues are real and negative throughout the coexistence regime. For generic perturbations, the long-time relaxation is therefore controlled by the eigenvalue closest to zero,
\begin{equation}
\lambda_{\rm slow}=
\frac{1}{2}
\left[
\mathrm{Tr}(J^*)+
\sqrt{\mathrm{Tr}(J^*)^2-4\det(J^*)}
\right],
\end{equation}
which defines the characteristic relaxation time
\begin{equation}
\tau_{\rm slow}=\frac{1}{|\lambda_{\rm slow}|}.
\end{equation}
Since the off-diagonal elements of $J^*$ are nonzero throughout the coexistence regime, both dynamical variables participate in the slow eigenmode.

The critical behavior of the relaxation time can be obtained by approaching either threshold from within the coexistence regime. At both thresholds, the determinant of the Jacobian vanishes while its trace remains finite and negative. Expanding the slow eigenvalue gives
\begin{equation}
\lambda_{\rm slow}=
\frac{\det(J^*)}{\mathrm{Tr}(J^*)}
+\mathcal{O}\left(
\frac{[\det(J^*)]^2}{[\mathrm{Tr}(J^*)]^3}
\right).
\end{equation}

Let us first approach the polarization barrier by writing
\begin{equation}
\beta=\beta_c^{(1)}+\epsilon,
\qquad \epsilon>0.
\end{equation}
Expanding the stationary alternative support around $\beta_c^{(1)}$, we obtain
\begin{equation}
A_2^*=
\frac{\delta}{[\beta_c^{(1)}]^2}\epsilon
+\mathcal{O}(\epsilon^2).
\end{equation}
Consequently,
\begin{equation}
\det(J^*)=
(\alpha+\mu)\epsilon+\mathcal{O}(\epsilon^2),
\end{equation}
whereas
\begin{equation}
\mathrm{Tr}(J^*)=
-(\alpha+\mu)+\mathcal{O}(\epsilon).
\end{equation}
Thus, the slow eigenvalue vanishes linearly with $\epsilon$,
\begin{equation}
\lambda_{\rm slow}=-\epsilon+\mathcal{O}(\epsilon^2),
\end{equation}
and the characteristic relaxation time diverges as
\begin{equation}
\tau_{\rm slow}\sim\frac{1}{\beta-\beta_c^{(1)}},
\qquad
\beta\to\beta_c^{(1)+}.
\label{eq:taucritical1}
\end{equation}

A similar analysis can be performed near the second critical threshold. Writing
\begin{equation}
\beta=\beta_c^{(2)}-\epsilon,
\qquad \epsilon>0,
\end{equation}
and noting that $A_2^*\to1$ as $\beta\to\beta_c^{(2)-}$, we obtain
\begin{equation}
\det(J^*)=
\mu\epsilon+\mathcal{O}(\epsilon^2)
\end{equation}
and
\begin{equation}
\mathrm{Tr}(J^*)=
-(\beta_c^{(2)}+\mu)+\mathcal{O}(\epsilon).
\end{equation}
The slow eigenvalue therefore behaves as
\begin{equation}
\lambda_{\rm slow}=
-\frac{\mu}{\beta_c^{(2)}+\mu}\epsilon
+\mathcal{O}(\epsilon^2),
\end{equation}
leading to
\begin{equation}
\tau_{\rm slow}\sim
\frac{\beta_c^{(2)}+\mu}
{\mu(\beta_c^{(2)}-\beta)},
\qquad
\beta\to\beta_c^{(2)-}.
\label{eq:taucritical2}
\end{equation}

Equations \eqref{eq:taucritical1} and \eqref{eq:taucritical2} reveal the presence of critical slowing down at both boundaries of the coexistence regime. Although the amplitudes of the divergences are different, the relaxation time diverges with an exponent equal to unity at both critical thresholds.

For the representative parameter values used in Fig. \ref{fig3}, $\alpha=\mu=\delta=1$, one has $\beta_c^{(1)}=1/2$, $\beta_c^{(2)}=1$, and
\begin{equation}
A_2^*=2-\frac{1}{\beta},
\qquad
P_2^*=1-\beta.
\end{equation}
In this case,
\begin{equation}
\mathrm{Tr}(J^*)=
1-2\beta-\frac{1}{\beta},
\end{equation}
and
\begin{equation}
\det(J^*)=
\left(2-\frac{1}{\beta}\right)(1-\beta).
\end{equation}

Expanding the slow eigenvalue around $\beta_c^{(1)}$, with $\epsilon=\beta-1/2$, gives
\begin{equation}
\lambda_{\rm slow}=
-\epsilon+\frac{5}{2}\epsilon^2
+\mathcal{O}(\epsilon^3),
\end{equation}
and hence
\begin{equation}
\tau_{\rm slow}=
\frac{1}{\epsilon}
\left[
1+\frac{5}{2}\epsilon+
\mathcal{O}(\epsilon^2)
\right].
\end{equation}
The leading term therefore recovers the inverse scaling $\tau_{\rm slow}\sim(\beta-\beta_c^{(1)})^{-1}$, whereas the higher-order terms account for the deviations from the asymptotic law observed farther from the critical point in Fig. \ref{fig3}.

For the same parameter values, the divergence at the second critical threshold is given by
\begin{equation}
\tau_{\rm slow}\sim\frac{2}{1-\beta},
\qquad \beta\to1^-.
\end{equation}

The divergence of the collective relaxation time near both thresholds is consistent with the algebraic relaxation of the two dynamical variables exactly at criticality, as derived in Appendix \ref{app:critical}.

To verify the analytical predictions, we employed two complementary numerical procedures, corresponding to Figs. \ref{fig3} and \ref{fig4}. The numerical relaxation times presented in Fig. \ref{fig3} were obtained by integrating Eqs. \eqref{eq1} and \eqref{eq2} using a fourth-order Runge-Kutta method with a time step $\Delta t=0.01$ and a maximum integration time $t_{\max}=3000$. We considered the initial conditions $A(0)=10^{-4}$ and $P(0)=\alpha/(\alpha+\mu)$, corresponding to an initially marginal alternative in an approximately stationary polarized environment. For each value of $\beta$, the numerical relaxation time was extracted from a linear regression of $\ln|A(t)-A_2^*|$ as a function of time, retaining only points satisfying
\begin{equation}
10^{-6}<\frac{|A(t)-A_2^*|}{A_2^*}<10^{-2}.
\end{equation}
This criterion restricts the fit to the asymptotic relaxation regime while avoiding excessively small deviations from the stationary state. The numerical relaxation time was then obtained as the negative inverse of the fitted slope. Reducing the integration time step by a factor of two produced relative changes in the estimated relaxation times smaller than $10^{-7}$.

For the numerical results presented in Fig. \ref{fig4}, we adopted a different procedure in order to independently extract the relaxation times from both dynamical variables throughout the coexistence regime. The original nonlinear dynamical equations were integrated using a fourth-order Runge-Kutta method with a maximum integration step $\Delta t=0.02$. For each value of $\beta$ within the coexistence regime, the initial conditions were chosen as $A(0)=A_2^*+\eta$ and $P(0)=P_2^*-\eta$, with
\begin{equation}
\eta=0.01\min\{A_2^*,1-A_2^*,P_2^*,1-P_2^*\}.
\end{equation}
This choice ensures that the initial perturbations remain within the physical domain.

The equations were integrated up to $t_{\rm max}=8\tau_{\rm slow}$, where $\tau_{\rm slow}$ is the analytical prediction obtained from the Jacobian. The numerical relaxation times were independently estimated from linear fits of $\ln|A(t)-A_2^*|$ and $\ln|P(t)-P_2^*|$ as functions of time, using 501 equally spaced points within the interval $3\tau_{\rm slow}\leq t\leq8\tau_{\rm slow}$.

The resulting numerical estimates agree with the analytical prediction, with relative deviations below $0.01\%$ for the parameter values considered, as shown in Fig. \ref{fig4} of the main text. In particular, the relaxation times independently extracted from the two dynamical variables are practically indistinguishable, confirming the collective nature of the slow relaxation mode.


\section{Robustness of the polarization barrier}
\label{robust_polar_barrier}

To investigate the robustness of our results with respect to the specific functional forms of the coupling terms, we consider the generalized model
\begin{eqnarray}
\frac{dA}{dt}&=&\beta A(1-A)-\delta Ah(P),\\
\frac{dP}{dt}&=&\alpha q(A)(1-P)-\mu P,
\end{eqnarray}
where $h(P)$ and $q(A)$ are smooth functions satisfying
\begin{equation}
h(0)=0,\quad h'(P)>0,
\end{equation}
and
\begin{equation}
q(0)=1,\quad q(1)=0,\quad q'(A)<0.
\end{equation}
These conditions preserve the mutual inhibition mechanism underlying the original model, which is recovered for $h(P)=P$ and $q(A)=1-A$.

The polarized stationary state remains unchanged, namely $(A_1^*,P_1^*)=(0,\alpha/(\alpha+\mu))$. The corresponding Jacobian matrix is
\begin{equation}
J_1=
\begin{pmatrix}
\beta-\delta h(P_1^*) & 0\\
\alpha q'(0)(1-P_1^*) & -(\alpha+\mu)
\end{pmatrix},
\end{equation}
whose eigenvalues are
\begin{equation}
\lambda_1=\beta-\delta h(P_1^*),
\qquad
\lambda_2=-(\alpha+\mu).
\end{equation}
Therefore, the polarized state loses stability at
\begin{equation}
\beta_c^{(1)}=
\delta h\left(\frac{\alpha}{\alpha+\mu}\right),
\end{equation}
and the generalized invasion criterion becomes
\begin{equation}
R_0=\frac{\beta}
{\delta h\left(\frac{\alpha}{\alpha+\mu}\right)}>1.
\end{equation}
Thus, the existence of a polarization barrier is preserved under nonlinear coupling functions and is independent of the particular form of $q(A)$ within the class considered here.

Similarly, the alternative-dominated stationary state $(A_3^*,P_3^*)=(1,0)$ remains unchanged, with Jacobian matrix
\begin{equation}
J_3=
\begin{pmatrix}
-\beta & -\delta h'(0)\\
\alpha q'(1) & -\mu
\end{pmatrix}.
\end{equation}
Since ${\rm Tr}(J_3)=-(\beta+\mu)<0$, its linear stability is determined by
\begin{equation}
\det(J_3)=\beta\mu+
\alpha\delta h'(0)q'(1).
\end{equation}
The corresponding stability threshold is therefore
\begin{equation}
\beta_c^{(2)}=
-\frac{\alpha\delta}{\mu}h'(0)q'(1).
\end{equation}

Unlike in the original model, however, the ordering $\beta_c^{(1)}<\beta_c^{(2)}$ is not guaranteed. In particular, if $\beta_c^{(2)}<\beta_c^{(1)}$, both extreme stationary states are locally stable within the interval $\beta_c^{(2)}<\beta<\beta_c^{(1)}$, giving rise to bistability.

These results indicate that the polarization barrier and the associated local invasion criterion are structural properties of the mutual inhibition mechanism within the class of models considered here, whereas the detailed phase  structure, including the existence of three regimes separated by continuous transitions, may depend on the specific functional forms of the coupling terms.


\section*{Acknowledgments}

Nuno Crokidakis acknowledges partial financial support from the Brazilian scientific funding agency Conselho Nacional de Desenvolvimento Científico e Tecnológico, Brazil (CNPq, Grants 308643/2023-2 and 406820/2025-2). During the preparation of this manuscript, the authors used ChatGPT by OpenAI in order to assist with language polishing, manuscript organization and reference management. After using this tool, the authors reviewed and edited the content as needed and take full responsibility for the content of the published article.

\reftitle{References}


\end{document}